\documentclass[conference]{IEEEtran}
\IEEEoverridecommandlockouts
\usepackage{cite}
\usepackage{amsmath,amssymb,amsfonts}
\usepackage{graphicx}
\usepackage{textcomp}
\usepackage{mathrsfs}
\usepackage{bm}
\usepackage{amsmath,amssymb}
\usepackage{subfig}
\usepackage{xcolor}
\usepackage{booktabs}
\allowdisplaybreaks[4]
\usepackage{setspace}
\def\BibTeX{{\rm B\kern-.05em{\sc i\kern-.025em b}\kern-.08em
    T\kern-.1667em\lower.7ex\hbox{E}\kern-.125emX}}
\usepackage{url}
\usepackage{multirow}

\newcommand{\wens}{\mathrm{wENS}}
\usepackage[hidelinks]{hyperref}
\begin{document}

\title{AVMS-Bench: A Dataset and Benchmark for Dispatching Autonomous EV Fleets as Mobile Storage under Lossy Telemetry}

\author{
\IEEEauthorblockN{
Taoyuan Yu\IEEEauthorrefmark{1},
Kui Wang\IEEEauthorrefmark{1},
Jian Zhong\IEEEauthorrefmark{2},
Zongdian Li\IEEEauthorrefmark{3},
and Tao Yu\IEEEauthorrefmark{1}
}
\IEEEauthorblockA{
\IEEEauthorrefmark{1}Department of Electrical and Electronic Engineering,
Institute of Science Tokyo, Tokyo, Japan\\
\IEEEauthorrefmark{2}School of Electrical and Electronic Engineering,
Nanyang Technological University, Singapore\\
\IEEEauthorrefmark{3}State Key Laboratory of Blockchain and Data Security,
Zhejiang University, Hangzhou, China\\
\IEEEauthorrefmark{1}\{yu.t.1805, kui.w.2c6a, yu.t.2c48\}@m.isct.ac.jp\\
\IEEEauthorrefmark{2}jian.zhong@ntu.edu.sg \quad
\IEEEauthorrefmark{3}zongdianli@zju.edu.cn 
}
}
\maketitle

\begin{abstract}
Fleets of autonomous electric vehicles (AVs) could carry energy to hospitals, water facilities and shelters during distribution outages. Studying this idea needs data that couple the feeder, the road network and the fleet, and that reflect what a dispatcher actually observes when communication is degraded. We are not aware of a public dataset of this kind. This paper releases AVMS-Bench, a dataset and benchmark built on two coupled systems, an IEEE 33-bus feeder with the Sioux Falls road network and an IEEE 69-bus feeder with the Eastern Massachusetts road network. It contains 301{,}800 outage scenarios with all hidden parameters, logged trajectories with hidden-state labels for 300{,}000 training episodes and every evaluation scenario, trained baseline checkpoints and per-scenario reference results. Repair times follow a lognormal fit to 1.71 million EAGLE-I outage events. Every evaluation scenario stores its random streams, so methods are compared on common random numbers. Two tasks are defined. Task~1 asks for the hidden grid, road and repair state from lossy and delayed telemetry. Task~2 asks for a closed-loop dispatch policy that minimises the weighted energy not served. The reference results show that a recurrent filter recovers bus and link states far better than the last received report on System~1 but not the link states on System~2, that no baseline predicts remaining repair time better than assuming the outage persists, and that the learned filter needs about a quarter of the training data before its dispatch beats an optimiser on stale telemetry. A clean-room regeneration reproduces every scenario file bit for bit and the published baseline results.
\end{abstract}


\section{Introduction}
\label{sec:intro}

\subsection{Background and Motivation}

Mobile energy resources can bridge the first hours of a distribution outage by carrying energy to critical loads \cite{ref1,ref2,ref3}. Electric vehicle fleets are a growing source of such energy \cite{ref4,ref5}, and autonomous fleets can be dispatched without mobilising drivers \cite{ref6,ref7,ref8}. At intersections, roadside units can support cooperative perception \cite{nishimoto} and coordinated driving \cite{smart,safety}. Vehicle networks can also distribute computation between edge and cloud resources \cite{edge}. A power outage can disrupt the infrastructure that autonomous fleets rely on. During the San Francisco outage of December 2025 many robotaxis stopped at dark intersections \cite{ref9}. A dispatcher in such an event sees the grid, the roads and its own vehicles only through telemetry that is lost and delayed, while signals without power and limits of the operational design domain (ODD) slow the vehicles down.

Restoration with mobile resources over coupled power and transport networks is an active topic. Optimisation studies route storage and repair crews over damaged roads \cite{ref3,ref4,ref11}, and others model power outages at communication base stations \cite{ref12}. Learning studies train dispatch policies with reinforcement learning \cite{ref13,ref14,ref15}. Each study builds its own test system, damage model and information assumptions. Results are therefore hard to compare, and a new method cannot be tested against earlier ones without re-implementing them. Most studies also assume that the dispatcher knows which lines failed and which roads are blocked when it decides.

Public environments exist for learning in power systems, for example for transmission topology control \cite{ref16}, demand response in buildings \cite{ref17}, active network management \cite{ref18}, volt-var control \cite{ref19} and multi-agent control \cite{ref20}. They do not contain a road network, mobile storage or degraded telemetry of a coupled system.

\subsection{Related Work}

\subsubsection{Mobile Resources Over Coupled Networks}
Mobile storage dispatch is usually formulated as stochastic or robust mixed-integer programming \cite{ref1,ref2,ref3,ref4}. Coupled models also account for interactions between distribution and transportation systems \cite{ref11}. Zhong et al.\ also model communication base stations that lose power, so that vehicles outside coverage cannot be dispatched \cite{ref12}. AV fleets have been dispatched to serve power during outages \cite{ref6}, to support critical buildings \cite{ref7} and to balance passenger and energy flows \cite{ref8}. These works evaluate on their own systems and do not release a common set of scenarios.

\subsubsection{Restoration Under Incomplete Information}
Communication interruptions leave parts of the feeder unobservable \cite{ref21}, and damage information arrives over time during inspection \cite{ref22}. Multi-agent reinforcement learning has been applied to mobile storage under partial observability of each agent \cite{ref13,ref15}. None of these works provides hidden-state labels that would allow the estimation step to be evaluated on its own.

\subsubsection{Benchmarks for Learning in Power Systems}
Grid2Op \cite{ref16}, CityLearn \cite{ref17}, Gym-ANM \cite{ref18}, PowerGym \cite{ref19} and PowerGridworld \cite{ref20} standardise environments for learning in power systems. AVMS-Bench differs in three ways. It couples a feeder with a road network and a vehicle fleet. It ships fixed scenario splits with their random streams instead of only a simulator. It provides labels of the hidden state for every logged step. The datasheet of the release follows Gebru et al.\ \cite{ref23}.

\subsection{Contributions}

This paper releases AVMS-Bench to fill this gap. Its contributions are as follows.
\begin{enumerate}
\item \textbf{Data.} Outage scenarios on two coupled systems with all hidden parameters and their random streams, logged trajectories with hidden-state labels, trained baseline checkpoints and per-scenario reference results, with fixed training, validation, test and shifted splits.
\item \textbf{Tasks and protocol.} An offline state-estimation task and a closed-loop dispatch task with metrics, masks and an evaluation protocol.
\item \textbf{Technical validation.} Physical checks of the network and repair models, scenario statistics and a clean-room reproduction of every scenario file and baseline result.
\item \textbf{Reference results.} Baselines for both tasks, a learning curve over the amount of training data and a compute budget.
\end{enumerate}
A companion study \cite{ref25} develops a world-model planner on the same testbed. This paper documents the data and the benchmark.

The rest of this paper is organized as follows. Section~\ref{sec:testbed} describes the testbed and Section~\ref{sec:dataset} the dataset and the tasks. Section~\ref{sec:validation} reports the technical validation and Section~\ref{sec:results} the reference results. Section~\ref{sec:usage} gives usage notes, and the last sections discuss limitations and availability and conclude.

\section{Testbed}
\label{sec:testbed}

\begin{figure*}[!t]
\centering
\includegraphics[width=\textwidth]{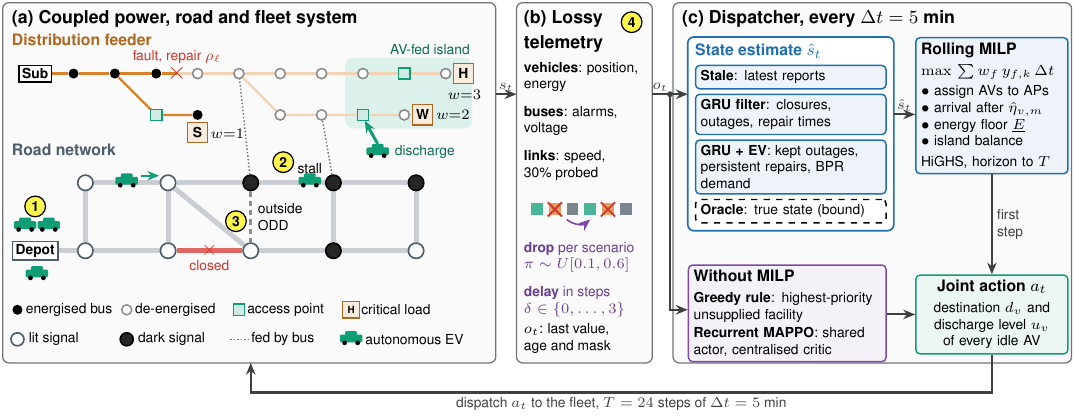}
\caption{Testbed and dispatch pipeline. (a) A fault de-energises part of the feeder, intersections fed by de-energised buses lose their signals, and AVs discharge at access points to supply critical loads in islands. (b) The dispatcher receives the state only through lossy and delayed telemetry. (c) The baselines map the observation history to a joint action, either through a state estimate and a rolling MILP or directly. The markers show the four AV-specific couplings: (1) no mobilisation delay, (2) dark signals that slow vehicles and cause stalls, (3) links outside the ODD and (4) lossy telemetry.}
\label{fig:overview}
\end{figure*}

Fig.~\ref{fig:overview} summarises the testbed, and Table~\ref{tab:params} lists its parameters. The main elements are as follows.

\textit{Feeder.} One to three lines fail at $t=0$. A failed line returns to service after a repair time drawn from a lognormal distribution fitted to EAGLE-I outage durations \cite{ref26,ref27}. Bus voltages follow LinDistFlow \cite{ref28}. A vehicle that discharges at an access point (AP) supplies the critical facilities in the island of de-energised buses connected to that AP.

\textit{Road network.} Each intersection belongs to its nearest bus, and its signal goes dark when that bus is de-energised. Link travel times follow the BPR function with TNTP parameters \cite{ref29} and a hidden background demand multiplier $\mu$. A dark signal at the head of a link doubles its travel time, and a vehicle that passes a dark intersection stalls for 5~min with probability 0.2. A storm closes a random set of links, and a further set of links lies outside the ODD of the vehicles.

\textit{Fleet.} Each idle vehicle chooses a destination among the APs, standby and the depot, and a discharge level of 0, one half or the full rated power. Vehicles drive on the shortest usable path and have no mobilisation delay.

\textit{Telemetry.} Vehicles report position and energy, buses report outage alarms and voltages, and a random 30\% of the links report a speed in each step. Each scenario draws a packet-drop probability and a delay of 0 to 3 steps. The observation stacks the last received value of every item, its age and a missingness mask, 1{,}134 values on System~1.

\textit{Objective.} The performance measure is the weighted energy not served of the critical facilities,
\begin{equation}
\wens=\sum_{t=0}^{T-1}\sum_{f}w_f\left(L_{f}-S_{f,t}\right)\Delta t,
\end{equation}
where $L_f$ is the demand and $S_{f,t}$ the supplied power of facility $f$.

\begin{table}[!t]
\centering
\caption{Parameters of the testbed.}
\label{tab:params}
\footnotesize
\setlength{\tabcolsep}{4pt}
\begin{tabular}{@{}p{2.15cm}p{6.25cm}@{}}
\toprule
Item & Value \\
\midrule
Systems & S1: IEEE 33-bus \cite{ref28} with Sioux Falls (24 nodes, 76 links) \cite{ref30,ref29}. S2: IEEE 69-bus \cite{ref31} with Eastern Massachusetts (74 nodes, 258 links) \cite{ref29}. \\
Time & $\Delta t=5$~min, $T=24$ steps, physical step 1~min \\
Critical loads (S1) & Hospital bus 17 ($w=3$, 160~kW), water bus 32 ($w=2$, 120~kW), shelter bus 24 ($w=1$, 80~kW) \\
Access points (S1) & Buses 16, 13, 31, 29, 23 \\
Faults & 1 to 3 lines at $t=0$ \\
Repair time & Lognormal, $\mu_{\ln}=4.38$, $\sigma_{\ln}=1.09$ (min), fitted to 1.71 million EAGLE-I events of 15~min to 24~h \\
Voltage limits & 0.90 to 1.05~p.u. (penalty) \\
Demand & $\mu\sim U[0.3,0.8]$, BPR travel times \\
Dark signal & Travel time $\times 2$, 5-min stall with probability 0.2 \\
Fleet & 12 AVs in evaluation, 6 to 24 in training, 80~kWh, 40~kW, energy floor 10\% \\
Telemetry & Drop probability $U[0.1,0.6]$ (shifted split 0.7 to 0.8), delay 0 to 3 steps, 30\% of links probed per step \\
\bottomrule
\end{tabular}
\end{table}

\section{Dataset}
\label{sec:dataset}

\subsection{Composition}

Table~\ref{tab:splits} lists the splits. Validation, test and shifted scenarios are stored in files. One random generator per split draws the scenarios in order, with seeds 1001, 2002 and 3003 on both systems. The shifted split has contiguous road damage and packet-drop rates of 0.7 to 0.8, outside the training range. Training scenarios are generated in chunks of 8{,}192 episodes from seed $10^7+c$ on System~1 and $7\cdot10^7+c$ on System~2, where $c$ is the chunk index.

\begin{table}[!t]
\centering
\caption{Splits. Every split has scenario files and logged trajectories.}
\label{tab:splits}
\footnotesize
\setlength{\tabcolsep}{4pt}
\begin{tabular}{@{}lrrrr@{}}
\toprule
System & Train & Validation & Test & Shifted \\
\midrule
System 1 & 200{,}000 & 200 & 500 & 200 \\
System 2 & 100{,}000 & 200 & 500 & 200 \\
\midrule
Seed & chunk seeds & 1001 & 2002 & 3003 \\
Purpose & training & tuning & reporting & robustness \\
\bottomrule
\end{tabular}
\end{table}

\textit{Scenario files} hold every hidden quantity of an episode: failed lines and their raw repair draws, closed links, links outside the ODD, the demand multiplier, the feeder load factor, per-facility load multipliers, the packet-drop probability, the delay, the initial fleet and the random streams used inside the episode for packet loss, link probing and stalls. Storing these streams means that every method sees the same losses and stalls in a given scenario, which makes paired comparisons exact. Repair draws beyond the 120-min episode are kept and flagged.

\textit{Trajectories} contain, for each step, the observation, the destination and discharge level of each vehicle slot, the reward, which slots can act, the served power and energy not served per facility, and three hidden-state labels: the outage status of every bus, the closure of every link and the remaining outage minutes of every critical facility. The demand multiplier is a scenario parameter. Training trajectories were logged with a mix of three behaviour policies in equal shares: uniform random actions, the greedy rule of Section~\ref{sec:results} and a noisy greedy rule. Validation, test and shifted trajectories use the same mix with fixed generators.

\textit{Reference results} contain the per-scenario wENS and the registry rows of every baseline number in this paper, so that a new method can be compared scenario by scenario without re-running the baselines. \textit{Checkpoints} contain the GRU filters (5 seeds on System~1, 3 on System~2) and the MAPPO policies.

The release holds 769 data files with a total of 23.4~GiB unpacked. Scenario files, checkpoints and reference results are in the git repository. The trajectories are distributed as two archives of 1.39 and 1.35~GB. Road-network files are not redistributed because of their terms of use. A script downloads them from the TNTP repository at a fixed commit and checks their SHA-256 hashes.

\subsection{Tasks and protocol}

\textit{Task 1, offline hidden-state estimation.} From the observation history up to step $t$, predict the outage status of every bus except the substation, the closure of every link outside the ODD, the remaining outage minutes of every de-energised critical facility and the demand multiplier $\mu$. The remaining minutes are capped at the minutes left in the episode. Binary targets are scored with the area under the ROC curve (AUROC) and average precision (AP), pooled over scenarios, steps and elements. Continuous targets are scored with the mean absolute error (MAE).

\textit{Task 2, closed-loop dispatch.} Control the fleet in the simulator to minimise wENS. Report wENS on the 500 test scenarios with a bootstrap 95\% interval, the mean of the worst 10\% of scenarios, the time to first supply, the area under the restoration curve and wENS on the 200 shifted scenarios. Methods are tuned on the validation split only and run once on test. Learned methods report their seeds.

\section{Technical Validation}
\label{sec:validation}

\subsection{Physical models}

\begin{figure}[!t]
\centering
\includegraphics[width=0.92\columnwidth]{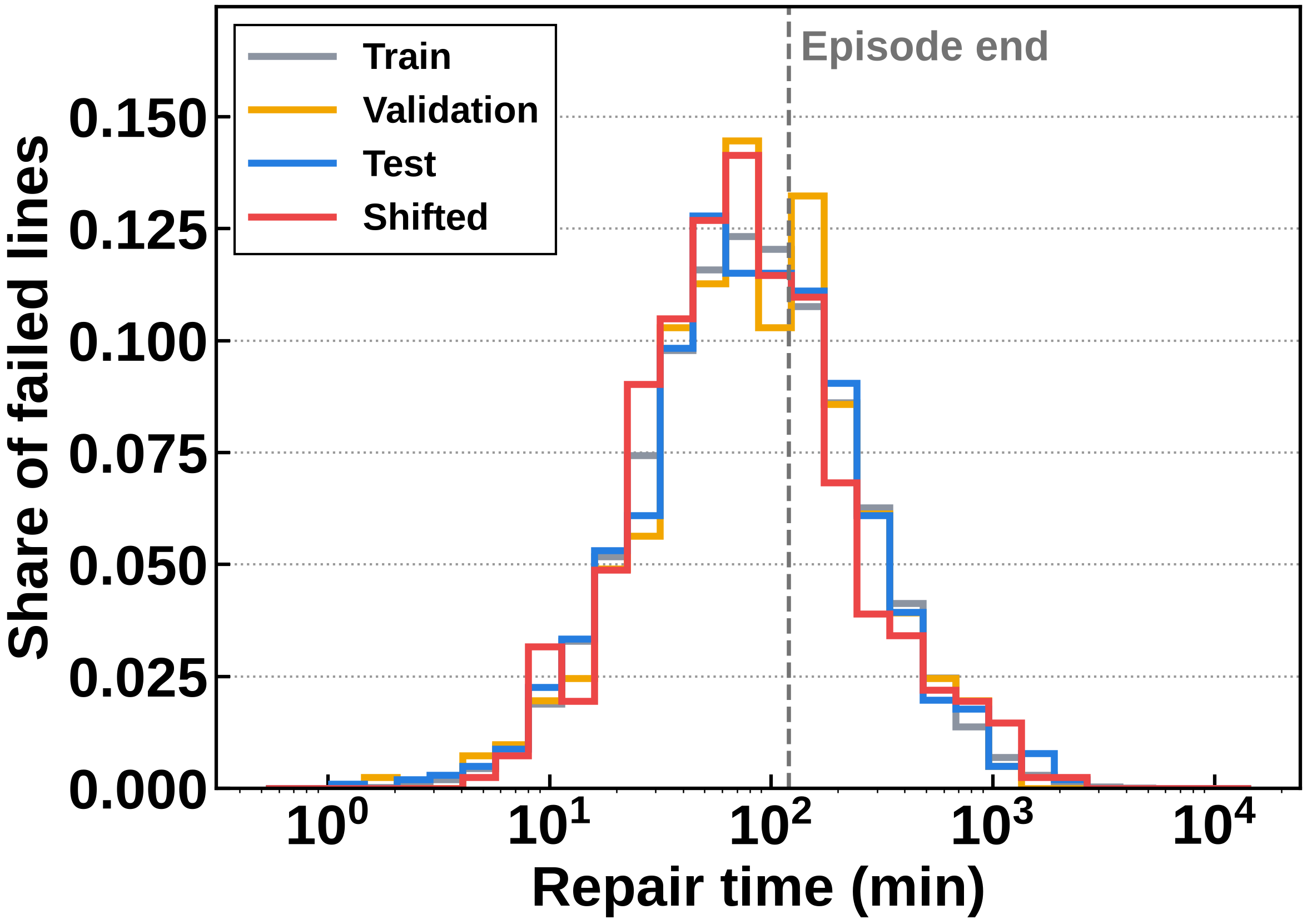}
\caption{Distribution of the raw repair times of the failed lines per split on System~1. The dashed line marks the end of the 120-min episode.}
\label{fig:repair}
\end{figure}

LinDistFlow matches AC power flow computed with pandapower \cite{ref32} with a mean absolute voltage error of $0.48\times10^{-3}$~p.u.\ over 29{,}629 bus samples. The lognormal repair model has a median of $e^{4.38}=79.8$~min. The released draws agree with it: the median repair time is 80.2~min in the System~1 training split, between 70.5 and 80.7~min in the other System~1 splits and between 74.6 and 79.3~min on System~2. About 64\% of the failed lines are repaired within the episode (Fig.~\ref{fig:repair}).

\subsection{Reproducibility}

The release code was separated from the research code into a new repository with a new history. Three checks were run. First, the release code reproduced the frozen System~1 test results of all six baselines for seed 0 with a difference of 0.000~kWh. Second, in a freshly created environment, all 16 scenario files were regenerated bit for bit. The regenerated trajectories were identical to the shipped ones in every array except the reward, which differed by at most $7.6\times10^{-6}$ in 101 entries because of floating-point summation on the GPU. Third, the baselines were re-run in the fresh environment. Seven of eight rows matched to 0.000~kWh. MAPPO seed~0 gave 384.2~kWh on the CPU and 387.2~kWh on the GPU, and the GPU value equals the published one. The greedy rule shows a similar device dependence (435.4~kWh on the CPU and 436.1~kWh on the GPU). The published numbers use the GPU for these two methods and the CPU for every MILP-based method, and the release documents this. All 769 data files pass a SHA-256 check after unpacking.

\begin{table*}[!t]
\centering
\caption{Scenario statistics per split, mean (standard deviation). Repair times are the raw lognormal draws, including those beyond the 120-min episode.}
\label{tab:stats}
\footnotesize
\begin{tabular}{@{}lcccccc@{}}
\toprule
 & \multicolumn{4}{c}{System 1 (IEEE 33-bus, Sioux Falls)} & \multicolumn{2}{c}{System 2 (IEEE 69-bus, EMA)} \\
\cmidrule(lr){2-5}\cmidrule(l){6-7}
Quantity & Train & Validation & Test & Shifted & Test & Shifted \\
 & ($n=200{,}000$) & ($n=200$) & ($n=500$) & ($n=200$) & ($n=500$) & ($n=200$) \\
\midrule
Failed lines & 2.04 {\scriptsize(0.81)} & 2.04 {\scriptsize(0.84)} & 2.03 {\scriptsize(0.82)} & 2.05 {\scriptsize(0.83)} & 2.14 {\scriptsize(0.78)} & 2.10 {\scriptsize(0.82)} \\
Not repaired in 120 min & 0.73 {\scriptsize(0.74)} & 0.78 {\scriptsize(0.77)} & 0.73 {\scriptsize(0.76)} & 0.67 {\scriptsize(0.70)} & 0.72 {\scriptsize(0.75)} & 0.74 {\scriptsize(0.71)} \\
Mean repair time (min) & 145.8 {\scriptsize(175.2)} & 134.9 {\scriptsize(118.1)} & 148.1 {\scriptsize(183.1)} & 142.8 {\scriptsize(155.2)} & 153.5 {\scriptsize(206.8)} & 152.4 {\scriptsize(159.4)} \\
Demand multiplier $\mu$ & 0.55 {\scriptsize(0.14)} & 0.53 {\scriptsize(0.14)} & 0.55 {\scriptsize(0.15)} & 0.54 {\scriptsize(0.15)} & 0.54 {\scriptsize(0.15)} & 0.56 {\scriptsize(0.14)} \\
Facility load multiplier & 1.00 {\scriptsize(0.07)} & 1.00 {\scriptsize(0.07)} & 1.00 {\scriptsize(0.07)} & 1.01 {\scriptsize(0.07)} & 1.00 {\scriptsize(0.07)} & 1.01 {\scriptsize(0.07)} \\
Packet-drop rate & 0.35 {\scriptsize(0.14)} & 0.33 {\scriptsize(0.14)} & 0.34 {\scriptsize(0.14)} & 0.75 {\scriptsize(0.03)} & 0.35 {\scriptsize(0.15)} & 0.75 {\scriptsize(0.03)} \\
Telemetry delay (steps) & 1.50 {\scriptsize(1.12)} & 1.41 {\scriptsize(1.14)} & 1.42 {\scriptsize(1.11)} & 1.55 {\scriptsize(1.10)} & 1.52 {\scriptsize(1.09)} & 1.49 {\scriptsize(1.13)} \\
Share of closed links & 0.15 {\scriptsize(0.08)} & 0.15 {\scriptsize(0.08)} & 0.15 {\scriptsize(0.08)} & 0.22 {\scriptsize(0.05)} & 0.15 {\scriptsize(0.07)} & 0.22 {\scriptsize(0.05)} \\
Share outside the ODD & 0.17 {\scriptsize(0.06)} & 0.17 {\scriptsize(0.07)} & 0.17 {\scriptsize(0.06)} & 0.16 {\scriptsize(0.05)} & 0.17 {\scriptsize(0.04)} & 0.16 {\scriptsize(0.03)} \\
Dark intersections at $t=0$ & 10.4 {\scriptsize(6.2)} & 9.9 {\scriptsize(6.3)} & 10.7 {\scriptsize(6.2)} & 10.1 {\scriptsize(6.2)} & 20.4 {\scriptsize(20.4)} & 20.7 {\scriptsize(20.5)} \\
Facilities out at $t=0$ & 1.73 {\scriptsize(0.73)} & 1.67 {\scriptsize(0.72)} & 1.73 {\scriptsize(0.73)} & 1.75 {\scriptsize(0.74)} & 1.63 {\scriptsize(0.69)} & 1.60 {\scriptsize(0.69)} \\
\bottomrule
\end{tabular}
\end{table*}

\subsection{Scenario statistics}

Table~\ref{tab:stats} summarises the splits. Training, validation and test scenarios are drawn from the same distribution, and their statistics agree. The shifted split differs where intended. Its packet-drop rate is 0.75 instead of 0.34 on average and its share of closed links is 0.22 instead of 0.15. A test scenario has on average 2.03 failed lines, 0.73 of which stay out beyond the episode, 10.7 dark intersections at the start and 1.73 critical facilities without power.

\begin{figure}[!t]
\centering
\includegraphics[width=0.92\columnwidth]{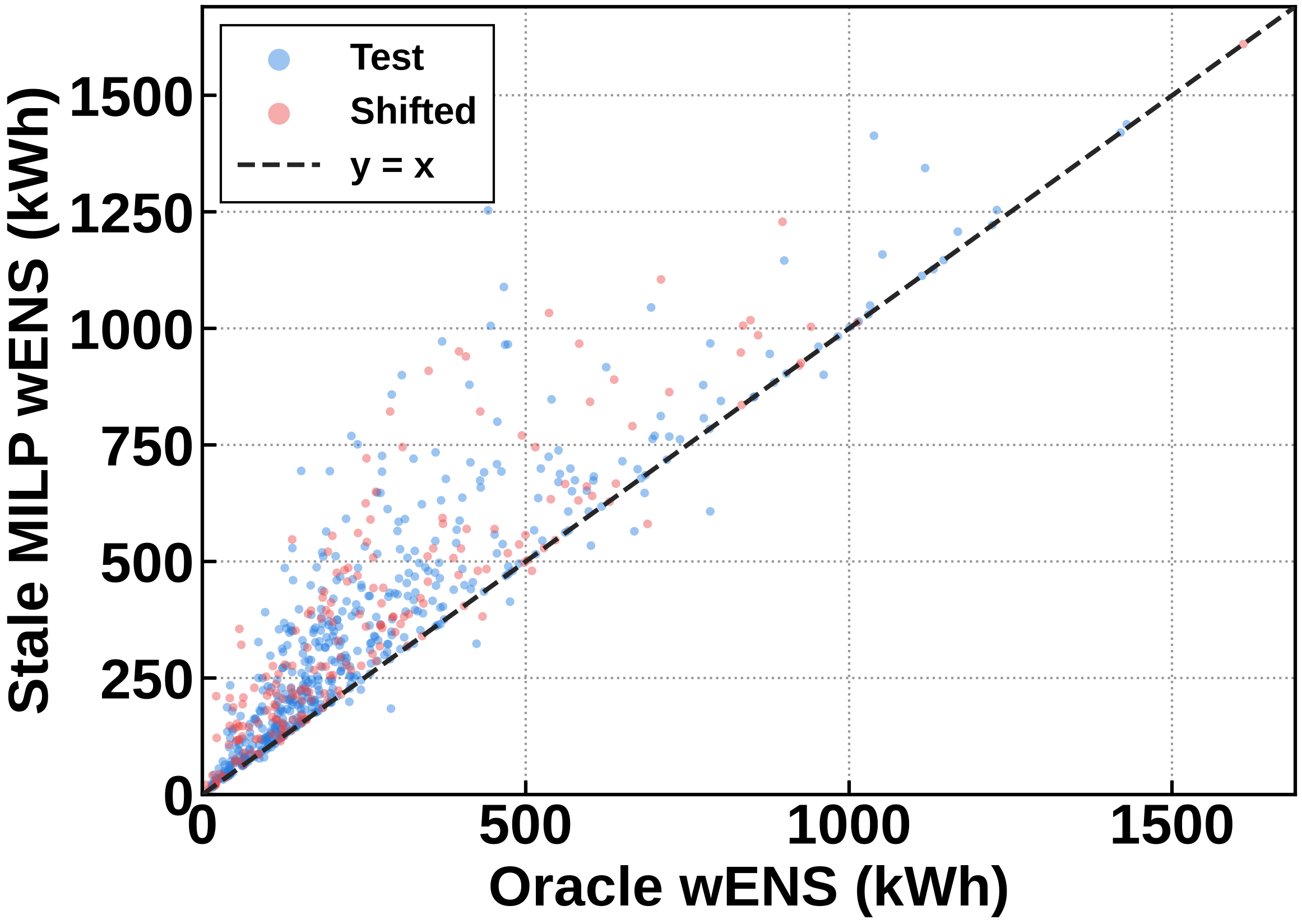}
\caption{Per-scenario wENS of the rolling MILP on stale telemetry against the same MILP on the true state, System~1. Points above the diagonal are scenarios where missing information costs energy.}
\label{fig:difficulty}
\end{figure}

Fig.~\ref{fig:difficulty} shows how much each System~1 scenario loses because of missing information. The gap between the rolling MILP on stale telemetry and the same MILP on the true state is positive in 85\% of the test scenarios. Its mean is 95.2~kWh and its median 56.5~kWh, so a minority of scenarios carries much of the loss. On the shifted split the mean gap grows to 119.1~kWh. On System~2 the gap is smaller (mean 57.2~kWh on test, 66.3~kWh on shifted).

\section{Reference Results}
\label{sec:results}

\subsection{Baselines}

\textit{Task 1.} \emph{Last report} uses the last received alarm or closure report and scores never-reported items as 0. For repair time it assumes that an outage lasts to the end of the episode. \emph{Prior} uses training-set base rates per bus, per link and per step and the training mean of $\mu$. \emph{BPR inversion} estimates $\mu$ by choosing, on an 81-point grid, the value that best explains the reported link speeds under the BPR function with and without a dark signal. \emph{GRU filter} is a recurrent network trained with simulator labels on the training trajectories.

\textit{Task 2.} The greedy rule sends idle vehicles to the AP that serves the highest-priority unsupplied facility. A rolling MILP assigns vehicles to APs and schedules discharge at every step, either on stale telemetry, on the GRU estimates, on the GRU estimates with an expected-value treatment of the uncertain quantities (EV-MILP), or on the true state as a bound. Recurrent MAPPO \cite{ref33} maps observations to actions directly.

\begin{table*}[!t]
\centering
\caption{Task 1 reference results. Pooled over scenarios, steps and masked elements. GRU filter: mean (standard deviation) over 5 training seeds on System 1 and 3 on System 2. Higher is better for AUROC and AP, lower for MAE. A dash marks a target the estimator does not predict.}
\label{tab:task1}
\footnotesize
\setlength{\tabcolsep}{5pt}
\begin{tabular}{@{}llcccccc@{}}
\toprule
Split & Estimator & Bus AUROC & Bus AP & Link AUROC & Link AP & Repair MAE (min) & $\mu$ MAE \\
\midrule
\multirow{4}{*}{System 1, test} & Last report & 0.928 & 0.858 & 0.883 & 0.808 & 18.3 & -- \\
 & Prior & 0.737 & 0.535 & 0.500 & 0.179 & 20.5 & 0.126 \\
 & BPR inversion & -- & -- & -- & -- & -- & 0.010 \\
 & GRU filter & 0.991 {\scriptsize(0.000)} & 0.974 {\scriptsize(0.001)} & 0.987 {\scriptsize(0.000)} & 0.961 {\scriptsize(0.001)} & 19.4 {\scriptsize(0.1)} & -- \\
\midrule
\multirow{4}{*}{System 1, shifted} & Last report & 0.840 & 0.690 & 0.754 & 0.639 & 20.3 & -- \\
 & Prior & 0.735 & 0.506 & 0.514 & 0.283 & 21.4 & 0.131 \\
 & BPR inversion & -- & -- & -- & -- & -- & 0.011 \\
 & GRU filter & 0.984 {\scriptsize(0.000)} & 0.948 {\scriptsize(0.001)} & 0.942 {\scriptsize(0.002)} & 0.891 {\scriptsize(0.003)} & 21.1 {\scriptsize(0.2)} & -- \\
\midrule
\multirow{4}{*}{System 2, test} & Last report & 0.922 & 0.821 & 0.877 & 0.798 & 21.6 & -- \\
 & Prior & 0.732 & 0.413 & 0.494 & 0.181 & 21.7 & 0.128 \\
 & BPR inversion & -- & -- & -- & -- & -- & 0.010 \\
 & GRU filter & 0.989 {\scriptsize(0.000)} & 0.949 {\scriptsize(0.003)} & 0.731 {\scriptsize(0.007)} & 0.424 {\scriptsize(0.014)} & 22.6 {\scriptsize(0.2)} & -- \\
\bottomrule
\end{tabular}
\end{table*}

\subsection{Task 1}

Table~\ref{tab:task1} shows four results.

\begin{figure}[!t]
\centering
\includegraphics[width=0.92\columnwidth]{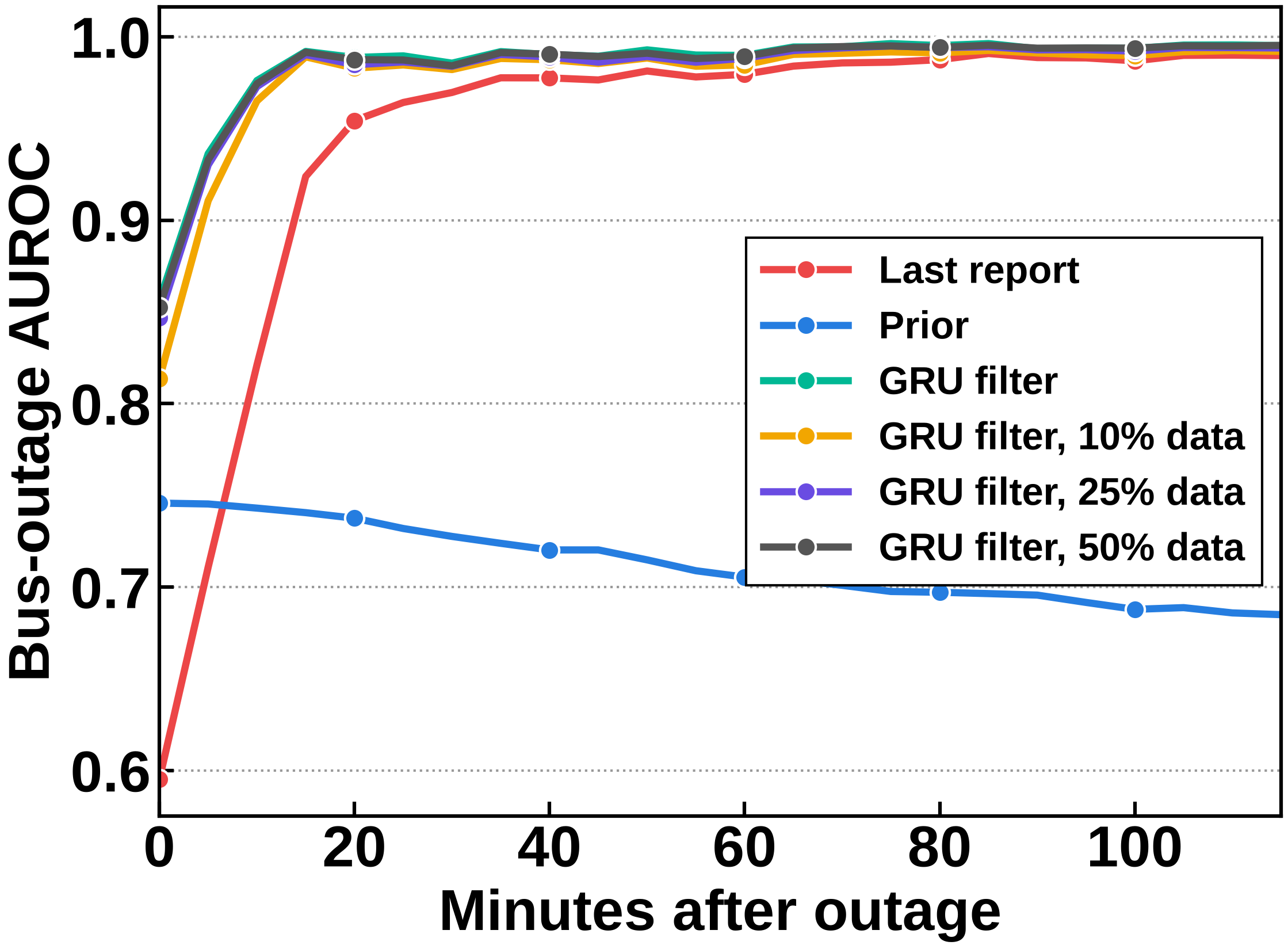}
\caption{Bus-outage AUROC over the episode, System~1 test. GRU filters trained on 10\% to 100\% of the training data are shown.}
\label{fig:busauroc}
\end{figure}

\textit{The GRU filter recovers bus and link states on System~1.} Its bus AUROC is 0.991 against 0.928 for the last report, and its link AUROC 0.987 against 0.883. The advantage remains on the shifted split (0.984 and 0.942 against 0.840 and 0.754). Fig.~\ref{fig:busauroc} shows that the gain lies in the first 20~min, before the reports of most buses have arrived. This is also when the first dispatch decisions are made.

\begin{figure}[!t]
\centering
\includegraphics[width=0.92\columnwidth]{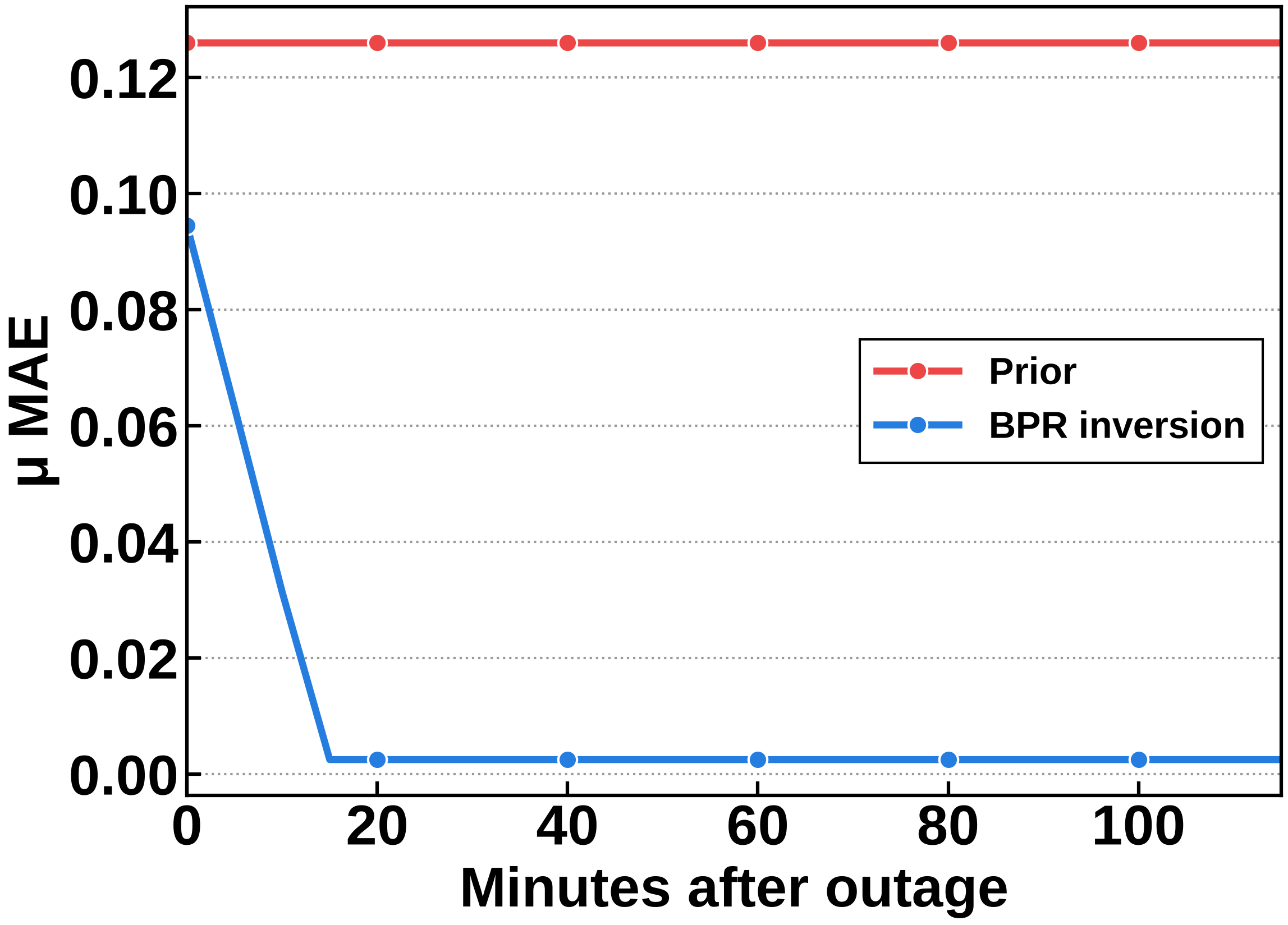}
\caption{MAE of the demand multiplier $\mu$ over the episode, System~1 test.}
\label{fig:mu}
\end{figure}

\textit{The demand multiplier is identifiable from physics.} BPR inversion reaches an MAE of 0.0025 by the fifth step, against 0.126 for the prior (Fig.~\ref{fig:mu}). With the road model known, a few link speeds thus suffice to estimate the demand multiplier.

\textit{No baseline predicts remaining repair time.} The GRU filter has an MAE of 19.4~min, slightly worse than assuming the outage persists (18.3~min). Telemetry carries little information about when a line will return, and this target remains open.

\begin{figure}[!t]
\centering
\includegraphics[width=0.92\columnwidth]{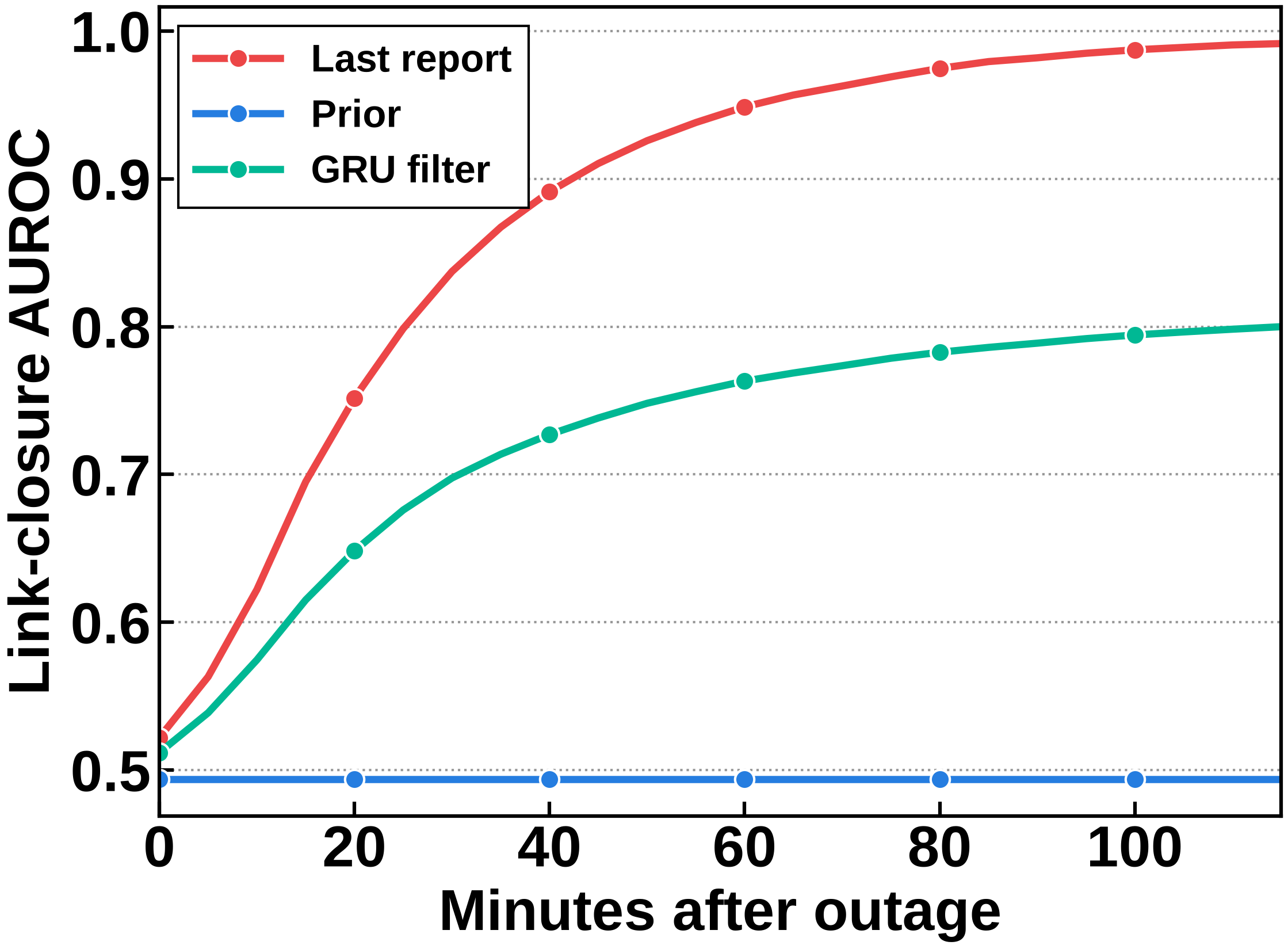}
\caption{Link-closure AUROC over the episode, System~2 test. The released GRU filters stay below the last received report.}
\label{fig:s2link}
\end{figure}

\textit{The System~2 filter is weak on links.} On System~2 the GRU filter keeps a high bus AUROC (0.989) but reaches a link AUROC of only 0.731, below the last report (0.877, Fig.~\ref{fig:s2link}). This matches its training log, whose link F1 was 0.55 against 0.96 on System~1. Weak link estimates may help explain why the GRU-based dispatchers trail the stale-telemetry MILP on System~2 (Table~\ref{tab:task2}).

\subsection{Task 2}

Table~\ref{tab:task2} gives the closed-loop reference results. On System~1 the GRU filter with EV-MILP is the best deployable baseline with 341.7~kWh, which closes about 20\% of the 95.2~kWh gap between stale telemetry and full information. Recurrent MAPPO is worse than the stale-telemetry MILP. On System~2 the ranking changes and the stale-telemetry MILP is the best deployable baseline. The companion study reports 308.1~kWh on the System~1 test split and 364.3~kWh on the System~2 test split for a world-model planner \cite{ref25}.

\begin{table}[!t]
\centering
\caption{Task 2 reference results, wENS in kWh, 12 AVs. System~1 test with bootstrap 95\% interval. Learned methods: mean over 5 (System~1) or 3 (System~2) seeds.}
\label{tab:task2}
\footnotesize
\setlength{\tabcolsep}{2.2pt}
\begin{tabular}{@{}lcccc@{}}
\toprule
 & \multicolumn{2}{c}{System 1} & \multicolumn{2}{c}{System 2} \\
\cmidrule(lr){2-3}\cmidrule(l){4-5}
Method & Test & Shifted & Test & Shifted \\
\midrule
Greedy rule & 436.1 {\scriptsize[410.1, 462.9]} & 431.0 & 529.2 & 542.2 \\
MILP, stale telemetry & 361.0 {\scriptsize[337.1, 385.5]} & 393.9 & \textbf{386.9} & \textbf{425.2} \\
GRU filter + MILP & 351.4 {\scriptsize[328.1, 375.3]} & 384.2 & 406.2 & 447.7 \\
GRU filter + EV-MILP & \textbf{341.7} {\scriptsize[318.6, 365.5]} & \textbf{377.9} & 394.8 & 436.8 \\
Recurrent MAPPO & 380.3 {\scriptsize[356.3, 404.9]} & 392.6 & 415.6 & 475.1 \\
\midrule
MILP, full info.$^{\ast}$ & 265.8 {\scriptsize[245.0, 287.3]} & 274.7 & 329.6 & 359.0 \\
\bottomrule
\multicolumn{5}{@{}l}{\footnotesize $^{\ast}$Uses the true hidden state (a bound). Bold: best deployable.}
\end{tabular}
\end{table}

\begin{table}[!t]
\centering
\caption{Learning curve on System 1 (test). Nested subsets of the 200{,}000 training episodes, 3 seeds per subset and the 5 released seeds for 100\%. Mean (standard deviation). Reference wENS: stale-telemetry MILP 361.0~kWh, full-information MILP 265.8~kWh.}
\label{tab:lc}
\footnotesize
\setlength{\tabcolsep}{3pt}
\begin{tabular}{@{}ccccc@{}}
\toprule
Share & GRU + EV-MILP & GRU + MILP & Bus & Repair MAE \\
 & wENS (kWh) & wENS (kWh) & AUROC & (min) \\
\midrule
10\% & 370.8 {\scriptsize(7.2)} & 411.5 {\scriptsize(7.9)} & 0.984 & 26.6 {\scriptsize(0.6)} \\
25\% & 344.9 {\scriptsize(1.0)} & 370.4 {\scriptsize(1.4)} & 0.988 & 23.7 {\scriptsize(0.4)} \\
50\% & 344.5 {\scriptsize(2.4)} & 356.5 {\scriptsize(2.9)} & 0.990 & 20.8 {\scriptsize(0.2)} \\
100\% & 341.7 {\scriptsize(0.8)} & 351.4 {\scriptsize(1.4)} & 0.991 & 19.4 {\scriptsize(0.1)} \\
\bottomrule
\end{tabular}
\end{table}

\subsection{Learning curve}

\begin{figure}[!t]
\centering
\includegraphics[width=0.92\columnwidth]{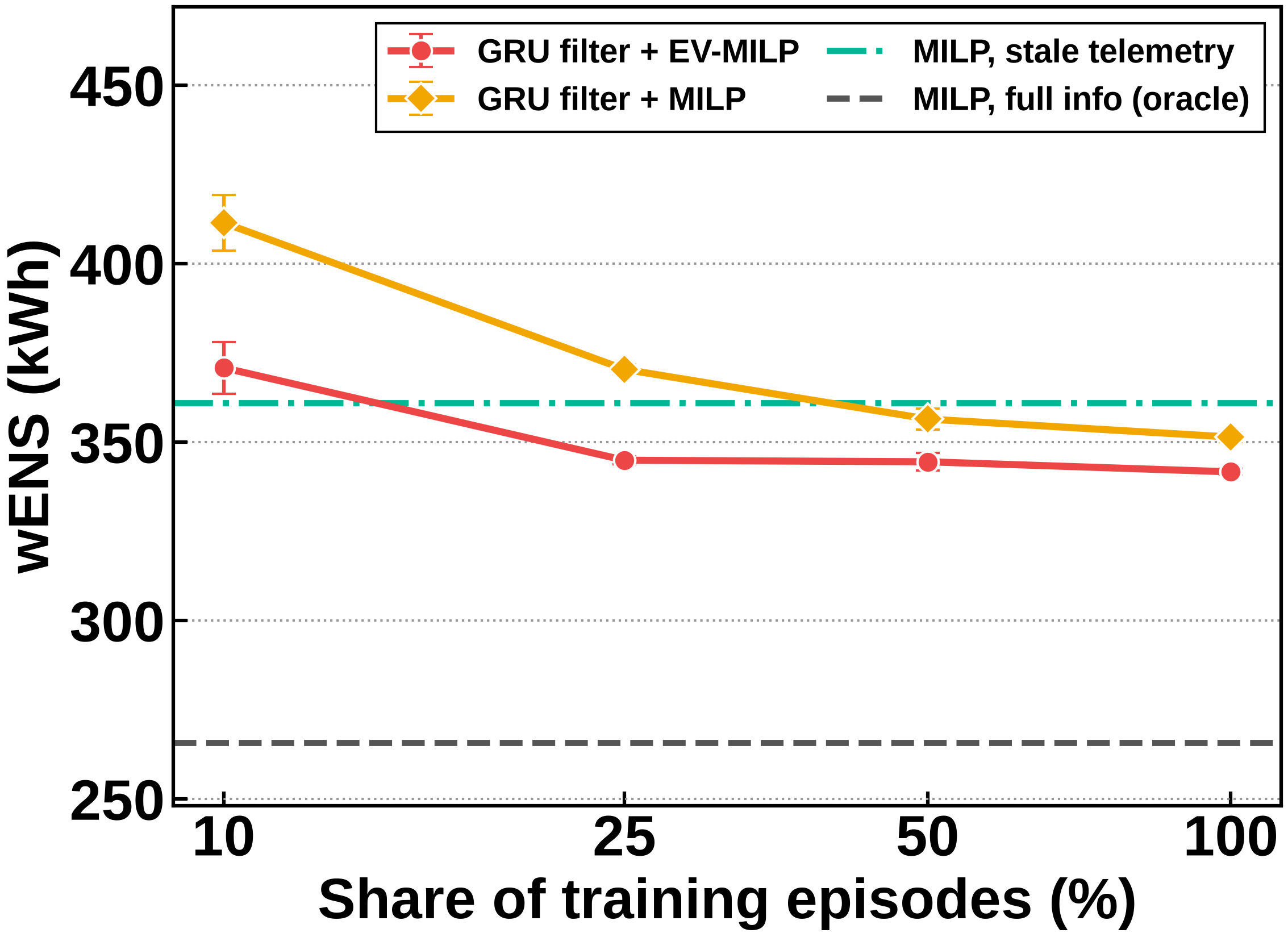}
\caption{Closed-loop wENS against the share of training episodes, System~1 test. Error bars show the standard deviation over seeds.}
\label{fig:lc}
\end{figure}

To show how much of the training data a learned estimator needs, GRU filters were retrained on nested subsets of 10\%, 25\% and 50\% of the System~1 training episodes with the same number of updates as the full-data runs. Table~\ref{tab:lc} and Fig.~\ref{fig:lc} give the results. With 10\% of the data the GRU filter with plain MILP reaches 411.5~kWh, which is worse than the stale-telemetry MILP at 361.0~kWh. A poorly trained estimator is thus worse than no estimator. The EV-MILP variant beats the stale MILP from 25\% of the data on and changes little after that, while the plain variant keeps improving up to the full set. Bus AUROC changes only from 0.984 to 0.991 across the subsets, but the repair MAE falls from 26.6 to 19.4~min and the closed-loop wENS of the plain variant falls by 60~kWh. Small differences in an offline metric can therefore hide large differences in closed-loop performance, and Task~1 and Task~2 should be reported together.

\subsection{Compute}

Table~\ref{tab:compute} lists the compute budget on one workstation (NVIDIA RTX 4080 SUPER, Intel Core i7-14700K, 31~GiB RAM). Generating the 200{,}000 System~1 training episodes took 25~s of GPU time in chunks of 8{,}192 episodes, plus the time to write about 12~GiB of arrays. Training a GRU filter took 121 to 201~s per seed and MAPPO 491 to 604~s per seed on System~1. These training jobs shared the GPU with other jobs, so the times are upper bounds. Evaluating a baseline on the 500 test scenarios takes between 0.5~s and about 2~min. The longest single MILP solve took 4.9~s, within the 5-min decision interval.

\begin{table}[!t]
\centering
\caption{Wall time of a full evaluation on the 500 test scenarios and MILP solve times per call.}
\label{tab:compute}
\footnotesize
\setlength{\tabcolsep}{3.5pt}
\begin{tabular}{@{}lccccc@{}}
\toprule
 & \multicolumn{2}{c}{Wall time (s)} & \multicolumn{2}{c}{S1 MILP solve (ms)} \\
\cmidrule(lr){2-3}\cmidrule(l){4-5}
Method & S1 & S2 & mean & max \\
\midrule
Greedy rule & 0.5 & 7.7 & -- & -- \\
MILP, stale telemetry & 15.8 & 24.1 & 10.2 & 864 \\
GRU filter + MILP & 9.2 & 30.9 & 6.1 & 499 \\
GRU filter + EV-MILP & 68.9 & 127.4 & 39.5 & 4946 \\
Recurrent MAPPO & 0.5 & 0.6 & -- & -- \\
MILP, full information & 16.8 & 11.5 & 10.9 & 2650 \\
\bottomrule
\end{tabular}
\end{table}

\section{Usage Notes}
\label{sec:usage}

The repository README walks through installation, downloading the road networks and the trajectory archives, and evaluating a method. A Gymnasium-style wrapper exposes the simulator with the same observation as the logged data and returns the hidden state only when it is requested explicitly. New dispatch methods should be evaluated on the stored test and shifted scenarios, so that the per-scenario reference results support paired comparisons. Results should state the dataset version, the device and the training seeds. The greedy rule and MAPPO depend slightly on whether the simulator runs on a CPU or a GPU, as shown in Section~\ref{sec:validation}.

\section{Limitations}

All data are simulated with LinDistFlow and BPR models. The dark-signal travel-time factor, the stall probability, the share of links outside the ODD and the telemetry model are modelling assumptions, not measurements. The shifted split tests how performance changes under more severe packet loss. Packet losses are drawn independently within a scenario. The original System~2 training trajectories were deleted after training. The released ones were regenerated with the same code and seeds. The System~2 GRU checkpoints reach a loss on them equal to their logged training loss within 0.015, and a clearly higher loss on fresh episodes, which indicates that the regenerated episodes are their training data. The random streams of the training scenarios are not stored and are regenerated from the chunk seeds. The released System~2 GRU checkpoints are weak on link closures, as shown in Table~\ref{tab:task1}.

\section{Data and Code Availability}

Code is released under the MIT license at \url{https://github.com/yutaoyuan1/avms-bench}. Road networks follow the terms of the TNTP repository \cite{ref29} and are downloaded by a script. The IEEE 33-bus data come from pandapower \cite{ref32} and the IEEE 69-bus data from MATPOWER \cite{ref34}, under their source terms. EAGLE-I enters only through the fitted repair-time parameters \cite{ref26,ref27}.

\section{Conclusion}

AVMS-Bench provides scenarios, trajectories with hidden-state labels, checkpoints and reference results for dispatching autonomous EV fleets as mobile storage when telemetry is lossy and delayed. Its reference results point to three open problems: predicting remaining repair times, building estimators that transfer to a new feeder and road network, and turning offline estimation quality into closed-loop gains. The release is reproducible bit for bit at the level of scenarios and to the documented device at the level of results.

\end{document}